\documentclass[conference]{IEEEtran}
\IEEEoverridecommandlockouts

\usepackage[T1]{fontenc}
\usepackage[utf8]{inputenc}
\usepackage{amsmath,amssymb,mathtools,bm}
\usepackage{dsfont}
\usepackage{cite}
\usepackage{graphicx}
\usepackage{tikz}
\usepackage{stmaryrd} 
\usetikzlibrary{arrows.meta,positioning,fit,calc}

\newcommand{\vect}[1]{\boldsymbol{#1}}

\newcommand{\I}{\mathbf{I}}

\newcommand{\Zp}{\mathbb{Z}_{\geq 1}}

\newcommand{\R}{\mathbb{R}}
\newcommand{\Rp}{\mathbb{R}_{\geq 0}}
\newcommand{\C}{\mathbb{C}}

\newcommand{\defeq}{\triangleq}

\newtheorem{proposition}{Proposition}
\newtheorem{remark}{Remark}

\newcommand{\remarkend}{\mbox{}\hfill$\square$}

\begin{document}
	
	\title{Outage Probability of Distributed Multiple-Antenna MAC Networks in Cell-Free Architectures}
	
	\author{%
		\IEEEauthorblockN{Aria Nouri\IEEEauthorrefmark{1}, Fatemeh Khaledian\IEEEauthorrefmark{2},
			Reza Asvadi\IEEEauthorrefmark{2}, Mohd Azri Mohd Izhar\IEEEauthorrefmark{3},
			and Tad Matsumoto\IEEEauthorrefmark{4}}
		\IEEEauthorblockA{\IEEEauthorrefmark{1}Department of Electrical and Computer Engineering, University of Alberta, Edmonton, AB, Canada}
		\IEEEauthorblockA{\IEEEauthorrefmark{2}Faculty of Electrical Engineering, Shahid Beheshti University, Tehran, Iran}
		\IEEEauthorblockA{\IEEEauthorrefmark{3}Faculty of Artificial Intelligence, Universiti Teknologi Malaysia, Kuala Lumpur, Malaysia}
		\IEEEauthorblockA{\IEEEauthorrefmark{4}Japan Advanced Institute of Science and Technology, Ishikawa, Japan}
	}
	
	\maketitle
	
	\begin{abstract}
		We consider a setup where two independent binary memoryless information sources are delivered to their respective destination terminals over a two-hop cell-free wireless network. The first hop connects the sources to distributed multiple-antenna access points (APs) and is modeled as a network of multiple-antenna multiple-access channels (MA-MACs), while the second hop delivers the information from the APs to the destination terminals over noiseless links. We characterize the end-to-end outage probability under logarithmic-loss distortion and correlated Rayleigh fading. Monte Carlo simulations characterize the effects of AP and antenna diversity, as well as spatial and inter-user channel correlation, on the end-to-end outage probability.
	\end{abstract}
	
	\begin{IEEEkeywords}
		Cell-free networks, multiple-access channel, \text{outage} probability, logarithmic loss, source--channel separation.
	\end{IEEEkeywords}
	
	\section{Introduction}
	
\begin{figure}[t]
		\centering
		\includegraphics[scale=0.33]{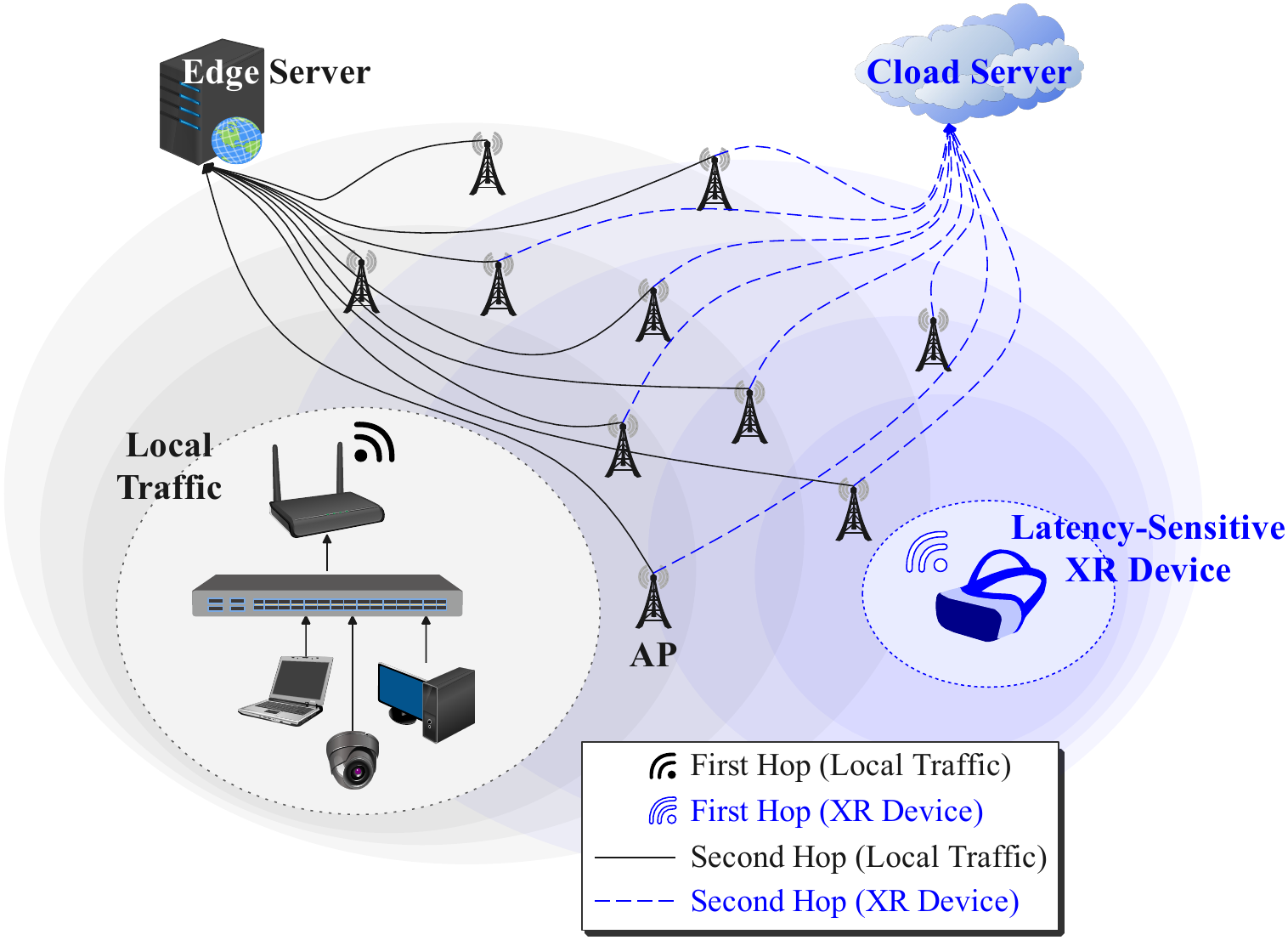}
		\caption{Two-hop relaying architecture in a cell-free network.\vspace*{15pt}}
		\label{fig:abstract}
	\end{figure}

	Cell-free distributed multiple-input multiple-output (MIMO) is a promising architecture for future wireless networks, in which geographically separated access points (APs) cooperate to provide coverage over a common service area~\cite{7827017,8845768,Demir2021CellFree}. We consider a two-hop delivery path: the first hop consists of the wireless links from the users to the APs, while the second hop connects the APs to the destination terminals (see Fig.~\ref{fig:abstract}). In the uplink of the first hop, multiple users transmit simultaneously over the same time--frequency resources, and each AP observes a multiple-access channel (MAC) through its local antenna array. Consequently, the first-hop network forms a collection of parallel, spatially distributed multiple-antenna multiple-access channels (MA-MACs), through which each AP obtains an independently faded, statistically distinct observation of the same user transmissions. Throughout this paper, we assume that the second hop (AP-to-destination links) is noiseless. This abstraction is widely adopted in cloud radio access networks (C-RANs), where compressed observations are forwarded over high-capacity optical-fiber links that are commonly modeled as error-free bit pipes owing to their extremely low bit-error rates~\cite{8425732}. Unlike the centralized architecture in C-RANs, where a central processor jointly decodes all users' data from the compressed AP observations~\cite{7590010}, each AP in our architecture performs local MAC decoding and forwards the recovered source indices over separate links to their intended destination terminals. This architecture enables user-specific routing of the decoded data streams, supporting distributed paradigms such as edge computing, where individual data streams are delivered to distinct localized data~centers.
	
	We consider independent information sources, each with a dedicated destination terminal. For analytical tractability, we focus on the two-source case in this paper, with the sources denoted by $X$ and $Y$; the analysis for more than two sources is a straightforward extension. The sources are compressed under a per-letter logarithmic-loss distortion criterion, and we adopt the end-to-end outage probability under this criterion as the reliability metric. This choice is motivated by emerging ultra-reliable and task-oriented applications, in which controlled distortion rather than perfect reconstruction is permissible~\cite{9448024,9511090,11421594,8731897}.
	
	The main contributions of this work are outlined as follows.
	\begin{itemize}
		\item We formulate the first-hop reception at each AP as a two-user vector Gaussian MAC under Rayleigh fading, characterized by spatial correlation across the receive antennas and a single inter-user channel correlation factor.
		
		\item Leveraging source--channel separation, we characterize the source-specific decoding region as the union of an interference-as-noise (IAN) region and a simultaneous nonunique decoding (SND) region, yielding exact per-AP outage events for the optimal random coding ensembles.
		
		\item Under a noiseless second hop, we derive a product-form expression for the end-to-end outage probability by leveraging the statistical independence of channel realizations across APs. This quantifies the performance improvement from increasing AP and antenna diversity.
		
		\item We reveal a non-monotonic dependence of the end-to-end outage probability of one source on the transmit power of the other: while initial increases in interference worsen the outage, further increases enable the decoder to transition from IAN to SND, hence improving reliability.
	\end{itemize}
	
	Throughout the paper, the sets of real numbers, non-negative reals, positive integers, and complex numbers are denoted by $\R$, $\Rp$, $\Zp$, and $\C$, respectively. The shorthand $\llbracket n \rrbracket \triangleq \{1,\dots,n\}$ is used for the set of the first $n\in\Zp$ positive integers. For $n\in\Zp$, the notation $\vect{X}^{n} \defeq (X(1),\ldots,X(n))$ is used for a time-indexed vector of random variables and $\vect{x}^{n} \defeq (x(1),\ldots,x(n))$ for its realization. The expectation operator is denoted by $\mathds{E}[\cdot]$. The trace and the determinant of a square matrix are denoted by $\,\operatorname{tr}(\cdot)\,$ and $\,\det[\cdot]$, respectively.
	
	\section{System Model}
	\label{sec:model}
	
	\subsection{Source Compression}
	We consider two independent binary memoryless information sources, $X$ and $Y$, each producing an independent and identically distributed (i.i.d.) sequence of length $n\in\Zp$, denoted by $\vect{x}^n\in\{0,1\}^n$ and $\vect{y}^n\in\{0,1\}^n$, respectively. Each~source block undergoes lossy compression to remove intrinsic source redundancy, producing a discrete source index
	\begin{equation*}
		m_X \defeq \varphi_X[\vect{x}^n], \qquad m_Y \defeq \varphi_Y[\vect{y}^n],
	\end{equation*}
	where the encoders are mappings $\varphi_X:\{0,1\}^n\to\llbracket 2^{nR_X}\rrbracket$ and $\varphi_Y:\{0,1\}^n\to\llbracket 2^{nR_Y}\rrbracket$, with $R_X\in\Rp$ and $R_Y\in\Rp$ denoting the source-coding rates in bits per source symbol.
	
	The compression fidelity is measured using the per-letter logarithmic loss
	\begin{equation*}
		D_X \defeq \frac{1}{n}\sum_{t\in\llbracket n\rrbracket} \log_2\frac{1}{p_{X(t)\mid M_X}(X(t)\mid M_X)},
	\end{equation*}
	with $D_Y$ defined analogously. The system is required to satisfy the expected distortion constraints
	\begin{align}
		\limsup_{n\to\infty} \mathds{E}[D_X] \le d_X,\quad
		\limsup_{n\to\infty} \mathds{E}[D_Y] \le d_Y,
		\label{eq:dist:const}
	\end{align}
	for prescribed targets $d_X, d_Y \in \Rp$.
	
	\subsection{Distributed MA-MAC Transmission}
	
	The source indices $m_X$ and $m_Y$ are mapped to channel codewords $\vect{A}[m_X] = (A(1), \dots, A(N))$ and $\vect{B}[m_Y] = (B(1), \dots, B(N))$, respectively, where $N$ is the number of channel uses, specifying the bandwidth expansion factor $\eta \defeq N/n$ in channel uses per source symbol. For all $t \in \llbracket N \rrbracket$, the transmitted symbols $A(t)\in\C$ and $B(t)\in\C$ are drawn from independent, zero-mean, circularly symmetric complex Gaussian codebooks, subject to the average power constraints
	\begin{equation*}
		\frac{1}{N}\sum_{t\in\llbracket N\rrbracket} |A(t)|^2 \le P_X, \qquad \frac{1}{N}\sum_{t\in\llbracket N\rrbracket} |B(t)|^2 \le P_Y.
	\end{equation*}
	
	The first hop involves $K$ spatially distributed APs. AP $k\in\llbracket K\rrbracket$ is equipped with $N_k$ antennas, while both sources employ single-antenna transmitters. Let $\vect{G}_{u,k}\in\C^{N_k}$ denote the random channel vector from source $u\in\{X,Y\}$ to AP $k\in\llbracket K\rrbracket$. The channels are assumed to remain constant within each coherent transmission block of length $N$ and to be statistically independent across coherent blocks and across APs. For a given AP $k$, we adopt a correlated Rayleigh fading model in which the two channel vectors $\vect{G}_{X,k}$ and $\vect{G}_{Y,k}$ are jointly proper complex Gaussian,
	\begin{equation}\label{eq:jointfading}
		\begin{bmatrix}
			\vect{G}_{X,k}
			\\
			\vect{G}_{Y,k}
		\end{bmatrix}
		\sim
		\mathcal{CN}\!\left(
		\vect{0},
		\begin{bmatrix}
			\mathbf{R}_{X,k}
			&
			\rho_k\,
			\mathbf{R}_{X,k}^{1/2}
			\mathbf{R}_{Y,k}^{1/2}
			\\[1mm]
			\rho_k^*\,
			\mathbf{R}_{Y,k}^{1/2}
			\mathbf{R}_{X,k}^{1/2}
			&
			\mathbf{R}_{Y,k}
		\end{bmatrix}
		\right).
	\end{equation}
	Here, $\mathbf{R}_{u,k}\in\C^{N_k\times N_k}$ is the Hermitian positive-definite spatial correlation matrix of the array at AP $k$ as seen by source $u\in\{X,Y\}$, satisfying $\operatorname{tr}(\mathbf{R}_{u,k})=N_k$; the coefficient $\rho_k\in\C$, with $|\rho_k|<1$, is the cross-correlation coefficient between corresponding entries of the two unit-variance latent channel vectors admitting the generative form defined below.
	
	For $u\in\{X,Y\}$ and all $k\in\llbracket K\rrbracket$, the model admits the generative form $\vect{G}_{u,k} = \mathbf{R}_{u,k}^{1/2} \tilde{\vect{G}}_{u,k}$, where $\tilde{\vect{G}}_{u,k}\sim\mathcal{CN}(\vect{0},\mathbf{I}_{N_k})$ are unit-variance latent vectors whose element-wise cross-correlation is $\mathds{E}[\tilde{\vect{G}}_{X,k}\tilde{\vect{G}}_{Y,k}^\dagger]=\rho_k\mathbf{I}_{N_k}$; substituting this factorization into the joint second-moment matrix yields the block covariance in~\eqref{eq:jointfading}, which is Hermitian positive definite if $\mathbf{R}_{u,k}$ is positive definite for $u\in\{X,Y\}$, and $|\rho_k|<1$. Each marginal channel vector follows the correlated Rayleigh-fading model $\vect{G}_{u,k}\sim\mathcal{CN}(\vect{0},\mathbf{R}_{u,k})$. The special case $\rho_k=0$ represents independent fading between the two sources, and $\mathbf{R}_{X,k}=\mathbf{R}_{Y,k}=\mathbf{I}_{N_k}$ represents spatially uncorrelated arrays.
	
	The received signal at AP $k$ in channel use $t\in\llbracket N\rrbracket$ is given by\footnote{The channel vectors $\vect{G}_{u,k}$ capture small-scale fading only. The large-scale effect of path loss is incorporated in the numerical evaluation of Section~\ref{sec:numerical}.}
	\begin{equation*}
		\vect{V}_k(t)
		=
		\vect{G}_{X,k}\,A(t)
		+
		\vect{G}_{Y,k}\,B(t)
		+
		\vect{Z}_k(t),
	\end{equation*}
	where $\vect{Z}_k(t)\sim\mathcal{CN}(\vect{0},\sigma^2\mathbf{I}_{N_k})$ is the additive white Gaussian noise (AWGN) vector. All noise variables are mutually independent and are independent of the sources, channel inputs, and fading coefficients. For all $k \in \llbracket K \rrbracket$, we assume that the channel state information (CSI) $\{\vect{G}_{X,k},\vect{G}_{Y,k}\}$ is available at AP $k$ but unavailable at the transmitters. Notice that for notational simplicity, we do not explicitly indicate that the local MA-MAC decoders and all ensuing probabilities and information quantities are conditioned on the available CSI.
	
	AP $k$ processes its observation sequence $(\vect{v}_k(t))_{t=1}^{N}$ using a local MA-MAC decoder
	$
	\check m_{u,k}
	\defeq
	\psi_{u,k}^{\mathrm{MAC}}
	\big[
	(\vect{v}_k(t))_{t=1}^{N}
	\big]$ for each $u\in\{X,Y\}$,
	where
	\begin{align}
		\psi_{X,k}^{\mathrm{MAC}}
		:
		\C^{N_k\times N}
		\to
		\llbracket 2^{nR_X}\rrbracket,\label{equ:MACDEC:X}
		\\
		\psi_{Y,k}^{\mathrm{MAC}}
		:
		\C^{N_k\times N}
		\to
		\llbracket 2^{nR_Y}\rrbracket,\label{equ:MACDEC:Y}
	\end{align}
	for all $k\in\llbracket K\rrbracket$.
	All APs subsequently employ a source-specific error-detection mechanism to validate their decoded source indices.\footnote{For instance, a universal-hash-based verification mechanism such as~\cite{WegmanCarter1981} may be employed. Specifically, by choosing a verification tag of length $\ell_n = o(n)$, the rate overhead $\ell_n/n$ vanishes asymptotically, and the corresponding undetected-error probability, bounded by $O(2^{-\ell_n})$, also converges to zero.} For $u\in\{X,Y\}$, let
	$
	\mathcal{S}_u
	\subseteq
	\llbracket K\rrbracket
	$
	denote the set of APs whose decoded source index $\check m_{u,k}$ is accepted by the validation mechanism. Under the preceding asymptotic assumption, we have
	$
	\mathcal{S}_u
	=
	\left\{
	k\in\llbracket K\rrbracket :
	\check m_{u,k}=m_u
	\right\},
	$
	with probability approaching one as $n\to\infty$. The APs
	$
	k\in\llbracket K\rrbracket\setminus\mathcal{S}_u
	$
	discard the corresponding decoded index $\check m_{u,k}$ and do not forward it over the second-hop links. Note that the successful sets $\mathcal{S}_X$ and $\mathcal{S}_Y$ are not necessarily identical, since an AP may recover one source index while failing to recover the other.
	
	\begin{figure*}[t]
		\centering
		\includegraphics[scale=0.76]{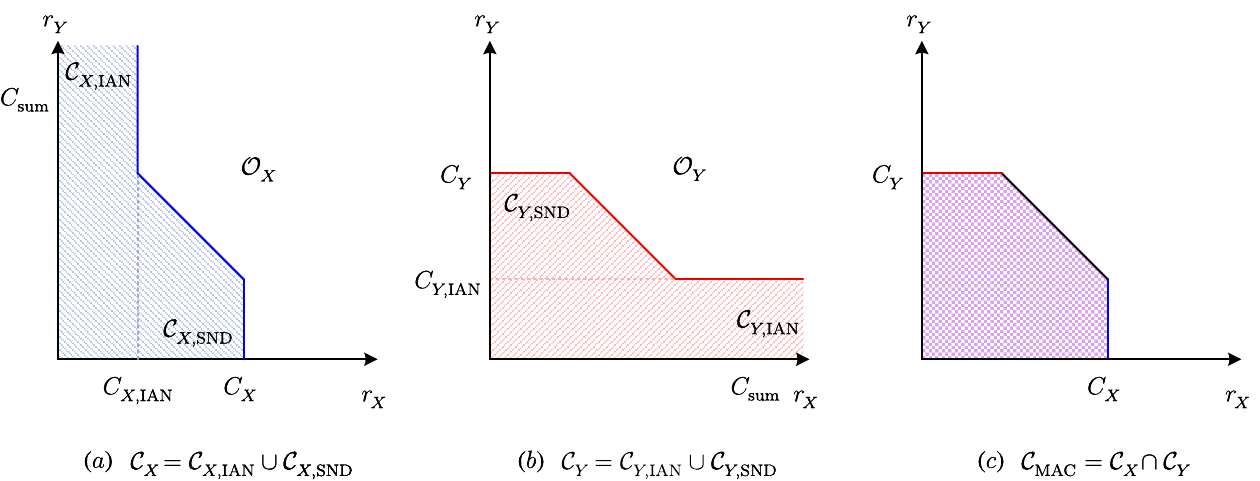}
		\caption{Source-specific spectral-efficiency regions for ($a$)~$X$-specific recovery $\mathcal{C}_{X,k}$, ($b$)~$Y$-specific recovery $\mathcal{C}_{Y,k}$, and ($c$)~their intersection, which coincides with the joint-recovery region $\mathcal{C}_{\mathrm{MAC},k}$. For visual clarity, the AP index $k$ is omitted in this figure.}
		\label{fig::ss:region}
	\end{figure*}
	
	\section{Information-Theoretic Regions\\ and Outage Analysis}
	\label{sec:outage}
	
	\subsection{Source--Channel Separation}
	To determine whether the target distortions are achievable over the channel, we invoke the source--channel separation theorem. Because the sources $X$ and $Y$ are independent and each is intended for a dedicated destination terminal, the first-hop transmission falls within the joint source--channel multiple-unicast with distortions (JSCMUD) framework~\cite[Sec.~III-B]{6671968}. For this class of networks, the separation theorem establishes that separate source and channel coding is asymptotically optimal~\cite[Sec.~V, Theorem~2]{6671968}. Consequently, the end-to-end outage probability can be analyzed in two decoupled stages: (i) source compression; (ii) channel transmission.
	
	(i) The source-coding stage determines the minimum rates required to achieve the target expected distortions $d_X$ and $d_Y$ in~\eqref{eq:dist:const}. These rates are dictated by the rate--distortion functions
	\begin{equation*}
		R_X(d_X) = H(X) - d_X, \qquad R_Y(d_Y) = H(Y) - d_Y,
	\end{equation*}
	measured in bits per source symbol. (ii) The channel-coding stage then maps these source blocks of length $n$ to channel codewords of length $N\in\Zp$. Dividing the source-coding rates by the bandwidth expansion factor $\eta = N/n$ yields the minimum required spectral efficiencies in bits per channel use
	\begin{equation*}
		r_X = \frac{R_X(d_X)}{\eta}, \qquad r_Y = \frac{R_Y(d_Y)}{\eta}.
	\end{equation*}
	Source recovery at an AP is then feasible if and only if the first-hop MA-MAC can reliably support these spectral efficiencies. This decoupled view bridges the application-layer distortion targets to the physical-layer MA-MAC capacities.
	
	\subsection{Distributed MA-MAC Capacities}
	For a fixed channel realization $(\vect{g}_{X,k}, \vect{g}_{Y,k})$ at AP $k\in\llbracket K \rrbracket$, the individual capacities for source $X$ and source $Y$, and the sum capacity of the two-user vector MA-MAC are given by
	\begin{align*}
		C_{X,k} &\!=\! \log_2\!\Big(1+\frac{P_X}{\sigma^2}\|\vect{g}_{X,k}\|^2\Big),\\
		C_{Y,k} &\!=\! \log_2\!\Big(1+\frac{P_Y}{\sigma^2}\|\vect{g}_{Y,k}\|^2\Big),\\
		C_{\mathrm{sum},k} &\!=\! \log_2\det\!\Big(\I_{N_k}\!\!+\!\frac{P_X}{\sigma^2}\vect{g}_{X,k}\vect{g}_{X,k}^\dagger
		\!\!+\!\frac{P_Y}{\sigma^2}\vect{g}_{Y,k}\vect{g}_{Y,k}^\dagger\Big).
	\end{align*}
	If AP $k$ is required to recover \emph{both} source indices simultaneously, the achievable spectral-efficiency region is the standard MAC region
	\begin{equation*}
		\mathcal{C}_{\mathrm{MAC},k} = \left\{(r_X,r_Y):
		\begin{array}{l}
			r_X\le C_{X,k}, \\
			r_Y\le C_{Y,k}, \\
			r_X+r_Y\le C_{\mathrm{sum},k}
		\end{array}
		\right\}.
	\end{equation*}
	
	\subsection{Source-Specific Decoding}
	In the considered distributed architecture, an AP is not required to successfully recover both source indices. Suppose that only the source index $M_X$ is required to be recovered reliably at AP $k$. Then, the resulting source-specific achievable region can be derived through two distinct decoding strategies:
	\begin{itemize}
		\item \emph{Interference-as-Noise (IAN):} The AP decodes $X$ while treating the transmission of $Y$ as additive Gaussian noise~\cite{7243329}. The resulting achievable rate for $X$ is $C_{X,\mathrm{IAN},k} \defeq C_{\mathrm{sum},k} - C_{Y,k}$. The corresponding region is specified by
		$\mathcal{C}_{X,\mathrm{IAN},k} = \{(r_X,r_Y): r_X\le C_{X,\mathrm{IAN},k}\}$.
		
		\item \emph{Simultaneous Nonunique Decoding (SND):} The AP exploits the $Y$-codebook structure but requires only a unique recovery of $M_X$, allowing $M_Y$ to be decoded nonuniquely~\cite{7243329}. The corresponding region is
		$\mathcal{C}_{X,\mathrm{SND},k} = \{(r_X,r_Y)\!:\! r_X\le C_{X,k},\ r_X+r_Y\le C_{\mathrm{sum},k}\}$.
	\end{itemize}
	By taking the union of these two strategies, and noting that SND is rate-optimal for random code ensembles with superposition coding and time-sharing~\cite{7243329}, the optimal source-specific achievable region for this code class at AP $k\in\llbracket K\rrbracket$ is
	\begin{equation*}
		\mathcal{C}_{X,k} \defeq \mathcal{C}_{X,\mathrm{IAN},k} \cup \mathcal{C}_{X,\mathrm{SND},k}.
	\end{equation*}
	The region $\mathcal{C}_{Y,k}$ for source $Y$ follows symmetrically.
	
	The source-specific spectral-efficiency regions $\mathcal{C}_{X,k}$ and $\mathcal{C}_{Y,k}$ are illustrated in Fig.~\ref{fig::ss:region}($a$) and ($b$), respectively. Furthermore, since $C_{\mathrm{sum},k} - C_{Y,k} = C_{X,\mathrm{IAN},k}$ and $C_{\mathrm{sum},k} - C_{X,k} = C_{Y,\mathrm{IAN},k}$, the intersection of the two source-specific regions satisfies $\mathcal{C}_{X,k} \cap \mathcal{C}_{Y,k} = \mathcal{C}_{\mathrm{MAC},k}$, as shown in Fig.~\ref{fig::ss:region}($c$).
	
	\subsection{First-Hop Outage Events}
	Source $X$ is reliably recoverable at AP $k$ if its required spectral-efficiency pair satisfies $(r_X, r_Y) \in \mathcal{C}_{X,k}$. Therefore, the source-specific outage event for source $X$ at AP $k$ is the complement of the achievable region
	\begin{align*}
		\mathcal{O}_{X,k}
		&= \big\{r_X>C_{X,\mathrm{IAN},k}\big\} \nonumber\\
		&\quad\cap\Big(\big\{r_X>C_{X,k}\big\}\cup\big\{r_X+r_Y>C_{\mathrm{sum},k}\big\}\Big).
	\end{align*}
	This expression captures the necessary and sufficient conditions for outage under the considered coding scheme. Since the region $\mathcal{C}_{X,k}$ is \emph{rate-optimal} for the class of random code ensembles with superposition coding and time-sharing~\cite{7243329}, this outage probability is exact for this specific code class. Conversely, because the general capacity region of the interference channel remains unknown and could potentially be larger, this outage probability serves as a rigorous \emph{upper bound} for arbitrary general coding schemes. Accordingly, the per-AP outage probability is
	\begin{equation*}
		p_{u,k} \defeq \Pr\!\big(\mathcal{O}_{u,k}\big), \qquad u\in\{X,Y\},
	\end{equation*}
	where the probability is taken over the joint distribution in~\eqref{eq:jointfading}.
	
	
	\subsection{End-to-End Outage Probability}
	\begin{proposition}
		\label{prop:e2e}
		Under the considered system model, the end-to-end outage probability for source $u\in\{X,Y\}$ is given by
		\begin{equation}
			P_{\mathrm{out},u}^{\mathrm{e2e}}=\prod_{k\in\llbracket K\rrbracket} p_{u,k}.
			\label{eq:e2e}
		\end{equation}
	\end{proposition}
	
	\begin{IEEEproof}
		Recall that the AP-to-destination links are assumed to be noiseless. Therefore, the destination terminal receives the correct source index $M_u$ whenever at least one AP successfully decodes and validates $M_u$. Consequently, the end-to-end outage event occurs if and only if every AP is in source-specific outage, i.e., $\mathcal{O}_{u,\mathrm{e2e}}=\bigcap_{k\in\llbracket K\rrbracket}\mathcal{O}_{u,k}$. Furthermore, since the first-hop channel realizations are statistically independent across the $K$ APs, the per-AP outage events $\{\mathcal{O}_{u,k}\}_{k\in\llbracket K\rrbracket}$ are mutually independent. The probability of their intersection then factors into the product of the individual per-AP outage probabilities $p_{u,k}$, which directly yields~\eqref{eq:e2e}.
	\end{IEEEproof}
	
	\begin{remark}
		The sets of APs that recover $M_X$ and $M_Y$ need not coincide, since an AP may succeed for one source and fail for the other. The two source-specific probabilities in~\eqref{eq:e2e} are therefore evaluated separately. While the cross-correlation $\rho_k$ couples the two sources' channels locally at each AP, the independence across APs yields the product form in~\eqref{eq:e2e}.
		\remarkend
	\end{remark}
	
	\section{Numerical Results}
	\label{sec:numerical}
	
	\begin{figure}[t]
		\centering
		\includegraphics[scale=1.0]{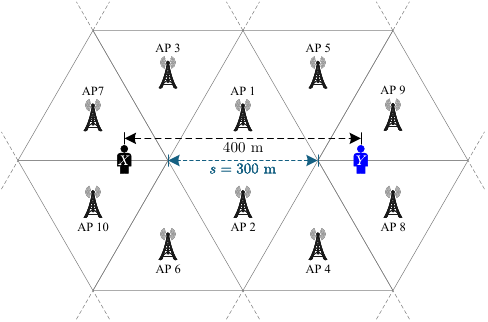}
		\caption{Simulation scenario: source positions and AP deployment on a flat-top triangular lattice of side $s=300$~m.}
		\label{fig:simsec}
	\end{figure}
	
	\begin{figure*}[t]
		\centering
		\includegraphics[scale=0.64]{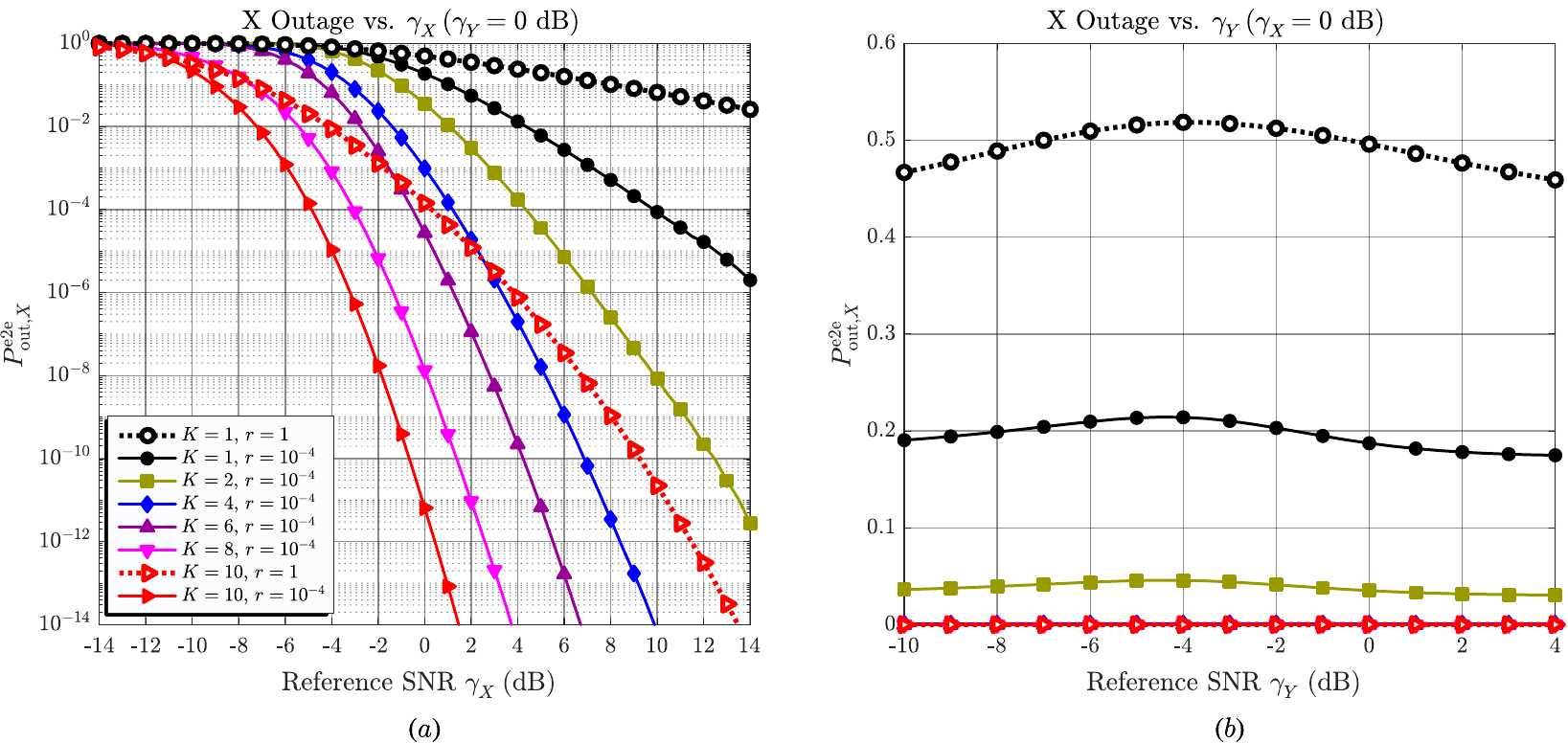}
		\caption{End-to-end outage probability with $N=4$ antennas per AP. Thin lines denote the uncorrelated setting ($r=10^{-4}$), while bold lines denote the fully correlated setting ($r=1$). ($a$)~$P_{\mathrm{out},X}^{\mathrm{e2e}}$ versus the first-hop reference SNR $\gamma_X$ with $\gamma_Y=0$~dB. ($b$)~$P_{\mathrm{out},X}^{\mathrm{e2e}}$ versus $\gamma_Y$ with $\gamma_X=0$~dB.}\vspace{12pt}
		\label{fig:noiseless:fronthaul:sc1:4}
	\end{figure*}
	
	For the numerical evaluation, the first-hop large-scale propagation effects are modeled using deterministic path-loss factors that depend on the source--AP distances~\cite{Demir2021CellFree,9448024}. The large-scale path loss is modeled as
	\begin{equation*}
		\ell_{u,k} = \ell_0\left(\frac{d_{u,k}}{d_0}\right)^{-\alpha},
	\end{equation*}
	where $d_{u,k}$ is the distance from source $u$ to AP $k$, with parameters $\ell_0=10^{-3.05}$, $d_0=1$~m, and $\alpha=3.67$ (3GPP Urban Microcell model~\cite[Eq.~(5.42)]{Demir2021CellFree}). The APs are placed at the centroids of a flat-top triangular lattice with side length $s=300$~m, as shown in Fig.~\ref{fig:simsec}. The two sources are located at $(-200,0)$~m and $(200,0)$~m, respectively.
	
	The first-hop reference signal-to-noise ratio (SNR) is defined as the average received SNR per antenna at the reference distance $d_{\mathrm{ref}}=s/\sqrt{3}\simeq173.2$~m
	\begin{align*}
		\gamma_u &\defeq \frac{P_u N^{-1} \mathds{E}\big[\|\vect{G}_{u,k}\|^2\big] \ell_0 \big(d_{\mathrm{ref}}/d_0\big)^{-\alpha}}{\sigma^2} \nonumber\\
		&= \frac{P_u \ell_0 \big(d_{\mathrm{ref}}/d_0\big)^{-\alpha}}{\sigma^2},
	\end{align*}
	where the second equality follows from $\mathds{E}[\|\vect{G}_{u,k}\|^2] = \operatorname{tr}(\mathbf{R}_{u,k}) = N$. This definition removes the array gain from the reference quantity, so that $\gamma_u$ does not depend on the number of antennas deployed at the APs. The average received SNR at AP $k$ is then given by $\gamma_u N_k (d_{u,k}/d_{\mathrm{ref}})^{-\alpha}$. Additionally, spatial correlation within each AP array is modeled by the exponential matrix $[\mathbf{R}]_{i,j}=r^{|i-j|}$ with $\mathbf{R}_{X,k}=\mathbf{R}_{Y,k}=\mathbf{R}$. The extremes $r\to 0$ and $r=1$ represent spatially uncorrelated and fully correlated arrays, respectively.
	
	We evaluate the network for $K\in\{1,2,4,6,8,10\}$ active APs, where the set of active AP indices corresponds to $\llbracket K \rrbracket$ as illustrated in Fig.~\ref{fig:simsec}. Because the network is symmetric with respect to the origin, the two sources have identical outage statistics when their SNRs and distortion targets coincide; thus, we report the performance for source $X$ only. The per-AP outage probabilities $p_{X,k}$ are estimated from $8\times10^6$ independent Monte Carlo realizations for each AP and then combined using the product form in~\eqref{eq:e2e}. This product form allows the end-to-end outage curves to reach values far below the $1/M$ resolution limit of a single Monte Carlo estimation.
	
	\begin{figure*}[t]
		\centering
		\includegraphics[scale=0.64]{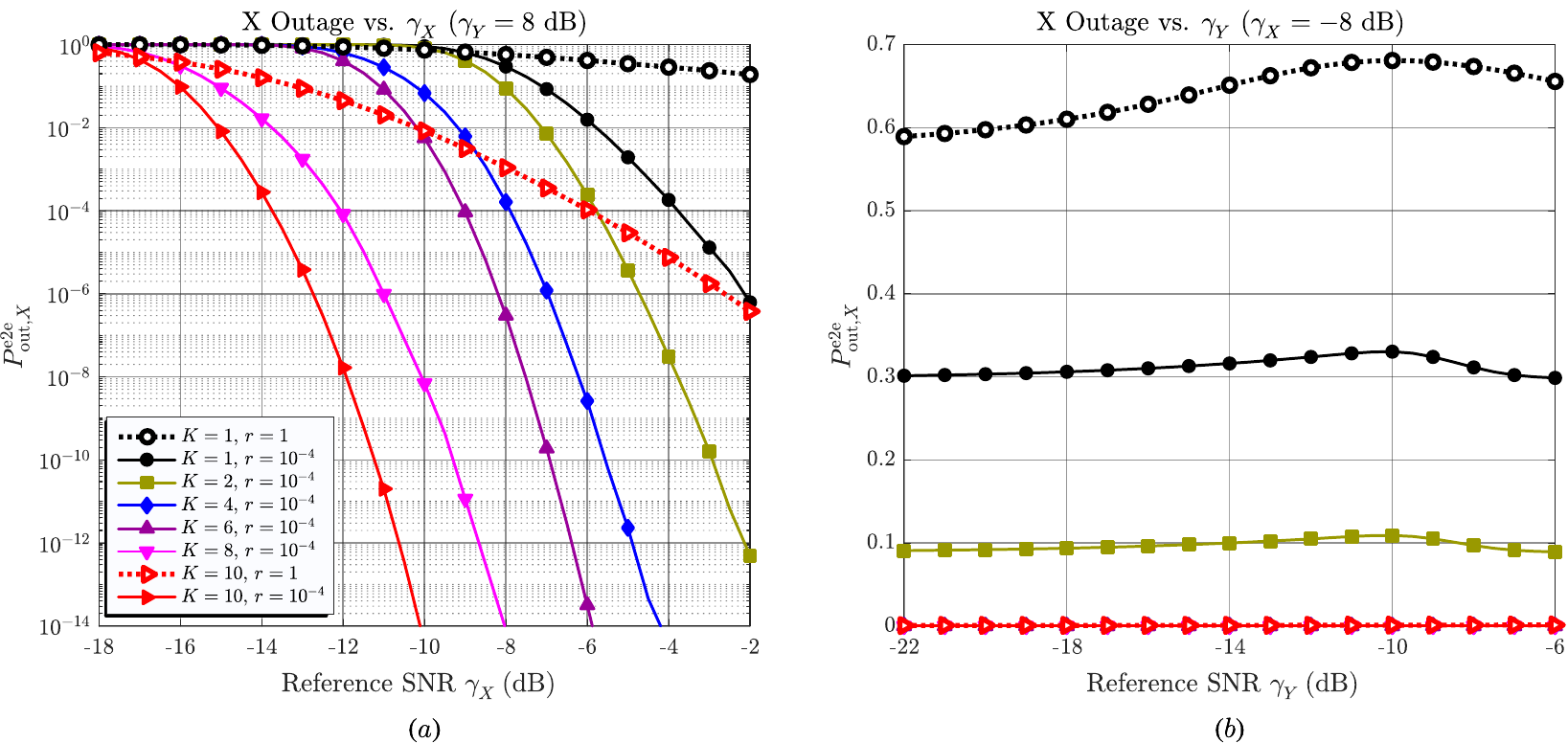}
		\caption{End-to-end outage probability with $N=16$ antennas per AP. Thin lines denote the uncorrelated setting ($r=10^{-4}$), while bold lines denote the fully correlated setting ($r=1$). ($a$)~$P_{\mathrm{out},X}^{\mathrm{e2e}}$ versus the first-hop reference SNR $\gamma_X$ with $\gamma_Y=8$~dB. ($b$)~$P_{\mathrm{out},X}^{\mathrm{e2e}}$ versus $\gamma_Y$ with $\gamma_X=-8$~dB.}
		\label{fig:noiseless:fronthaul:sc1:16}
	\end{figure*}
	
	\emph{Impact of AP and Antenna Diversity:} Because the APs are located at different distances, they experience distinct path losses and independent fading realizations. Each additional active AP contributes an independent spatial observation of the source transmission; thus, it introduces another multiplicative factor $p_{X,k} < 1$ to the end-to-end outage probability, yielding the steep waterfall behavior observed in Figs.~\ref{fig:noiseless:fronthaul:sc1:4}($a$) and \ref{fig:noiseless:fronthaul:sc1:16}($a$). Simultaneously, increasing the number of antennas $N$ per AP enhances the local array gain, which reduces the per-AP outage probability $p_{X,k}$ and consequently shifts the end-to-end curves to lower SNRs. However, under full spatial correlation ($r=1$), the antenna elements experience identically correlated fading, which eliminates the spatial diversity within the array.~Hence, the outage curves exhibit a significantly shallower decay compared to their uncorrelated counterparts, even as $N$ increases.
	
	\emph{Non-monotonic Interference Effect:} The interfering source $Y$ has a non-monotone impact on the outage of source $X$, as visible in Figs.~\ref{fig:noiseless:fronthaul:sc1:4}($b$) and \ref{fig:noiseless:fronthaul:sc1:16}($b$). As the transmit power $P_Y$ (or equivalently $\gamma_Y$) increases, the interference level at each AP grows, reducing the IAN capacity $C_{X,\mathrm{IAN},k}$ and shrinking the IAN region (see Fig.~\ref{fig::ss:region}($a$)). This initially worsens the outage probability for $X$. However, the same increase in $P_Y$ simultaneously raises the sum capacity $C_{\mathrm{sum},k}$, expanding the SND region and making the SND strategy viable. Once the decoder transitions from IAN to SND, it can decode $Y$ first, subtract its contribution, and then reliably decode $X$. This causes the outage probability of $X$ to decrease. Thus, the outage probability of $X$ exhibits a peak at an intermediate interference level; a purely IAN-based decoding strategy would fail to capture this non-monotonic behavior.
	
	\begin{figure}[t]
		\centering
		\includegraphics[scale=0.6]{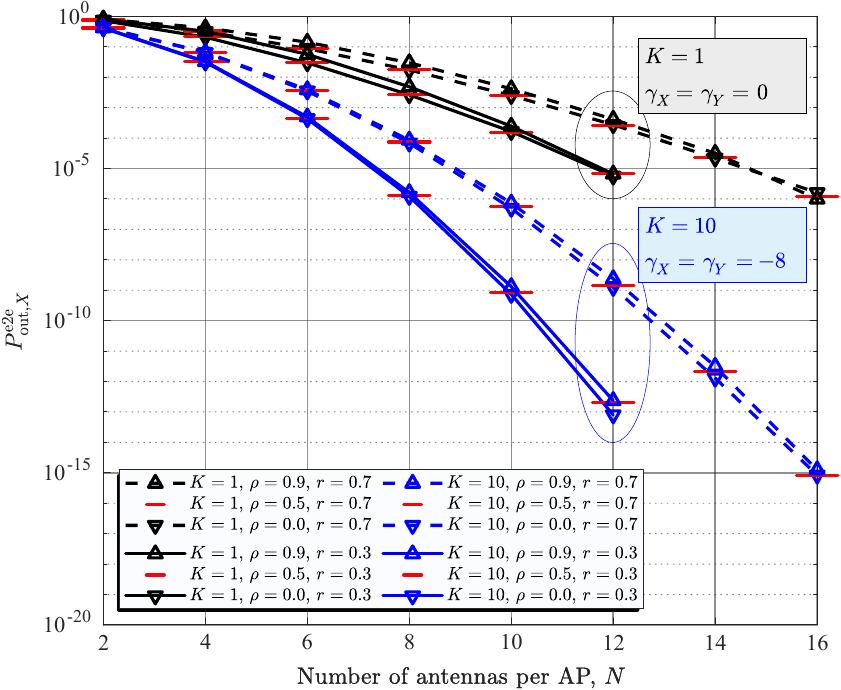}
		\caption{End-to-end outage probability versus the number of antennas per AP under spatially correlated MIMO channels. Note that the reference SNRs are fixed at $\gamma_X=\gamma_Y=0$~dB for $K=1$ and $\gamma_X=\gamma_Y=-8$~dB for $K=10$.}\vspace{16pt}
		\label{fig:noiseless:fronthaul:corr}
	\end{figure}
	
	\emph{Impact of Spatial Correlation:} Fig.~\ref{fig:noiseless:fronthaul:corr} investigates the effect of the antenna count $N\in\{2,4,\dots,16\}$ under intermediate spatial correlation levels $r\in\{0.3,0.7\}$ and cross-correlation coefficients $\rho\in\{0,0.5,0.9\}$. While increasing $N$ generally improves performance by providing higher array gains, spatial correlation progressively counteracts this benefit, leading to a saturation of the outage improvement at high correlation levels.
	
	\section{Conclusion}
	We investigated the uplink transmission of two independent lossy sources over a two-hop cell-free distributed MA-MAC network under a noiseless second-hop assumption. By leveraging logarithmic-loss distortion and source--channel separation, we determined the minimum required spectral efficiencies at the APs. We then characterized the source-specific decoding region at each AP as the union of IAN and SND strategies, yielding exact per-AP outage events for the optimal random coding ensemble. By exploiting the statistical independence of the first-hop fading across APs, we derived a product-form expression for the end-to-end outage probability. Ultimately, these results provide a unified framework for quantifying the interplay between multiuser interference, spatial correlation, and distributed diversity, offering precise guidelines for the deployment of cell-free networks under distortion requirements.
	
	\bibliographystyle{IEEEtran}
	\bibliography{citation_rep}

\begin{thebibliography}{10}
\providecommand{\url}[1]{#1}
\csname url@samestyle\endcsname
\providecommand{\newblock}{\relax}
\providecommand{\bibinfo}[2]{#2}
\providecommand{\BIBentrySTDinterwordspacing}{\spaceskip=0pt\relax}
\providecommand{\BIBentryALTinterwordstretchfactor}{4}
\providecommand{\BIBentryALTinterwordspacing}{\spaceskip=\fontdimen2\font plus
\BIBentryALTinterwordstretchfactor\fontdimen3\font minus
  \fontdimen4\font\relax}
\providecommand{\BIBforeignlanguage}[2]{{%
\expandafter\ifx\csname l@#1\endcsname\relax
\typeout{** WARNING: IEEEtran.bst: No hyphenation pattern has been}%
\typeout{** loaded for the language `#1'. Using the pattern for}%
\typeout{** the default language instead.}%
\else
\language=\csname l@#1\endcsname
\fi
#2}}
\providecommand{\BIBdecl}{\relax}
\BIBdecl

\bibitem{7827017}
H.~Q. Ngo, A.~Ashikhmin, H.~Yang, E.~G. Larsson, and T.~L. Marzetta,
  ``Cell-free massive \text{MIMO} versus small cells,'' \emph{IEEE Trans.\
  Wirel.\ Commun.}, vol.~16, no.~3, pp. 1834--1850, Mar. 2017.

\bibitem{8845768}
E.~Björnson and L.~Sanguinetti, ``Making cell-free massive \text{MIMO}
  competitive with \text{MMSE} processing and centralized implementation,''
  \emph{IEEE Trans.\ Wirel.\ Commun.}, vol.~19, no.~1, pp. 77--90, Jan. 2020.

\bibitem{Demir2021CellFree}
{\"O}.~T. Demir, E.~Bj{\"o}rnson, and L.~Sanguinetti, ``Foundations of
  user-centric cell-free massive {MIMO},'' \emph{Found. Trends Signal
  Process.}, vol.~14, no. 3-4, pp. 162--472, Jan. 2021.

\bibitem{8425732}
M.~Nangir, R.~Asvadi, M.~Ahmadian-Attari, and J.~Chen, ``Analysis and code
  design for the binary \text{CEO} problem under logarithmic loss,'' \emph{IEEE
  Trans.\ Commun.}, vol.~66, no.~12, pp. 6003--6014, Dec. 2018.

\bibitem{7590010}
Y.~Zhou, Y.~Xu, W.~Yu, and J.~Chen, ``On the optimal fronthaul compression and
  decoding strategies for uplink cloud radio access networks,'' \emph{IEEE
  Trans.\ Inf.\ Theory}, vol.~62, no.~12, pp. 7402--7418, Dec. 2016.

\bibitem{9448024}
S.~Song, J.~He, and T.~Matsumoto, ``Rate-distortion and outage probability
  analyses of \text{Wyner-Ziv} systems over multiple access channels,''
  \emph{IEEE Trans.\ Commun.}, vol.~69, no.~9, pp. 5807--5816, Sept. 2021.

\bibitem{9511090}
W.~Lin, L.~Li, J.~Yuan, Z.~Han, M.~Juntti, and T.~Matsumoto, ``Cooperative
  lossy communications in unmanned aerial vehicle networks: Age-of-information
  with outage probability,'' \emph{IEEE Trans.\ Veh.\ Technol.}, vol.~70,
  no.~10, pp. 10\,105--10\,120, Oct. 2021.

\bibitem{11421594}
F.~Khaledian, R.~Asvadi, I.~S. Adamou, W.~Lin, and T.~Matsumoto,
  ``Goal-oriented wireless sensor networks: Error exponent and outage analyses
  with distributed hypothesis testing,'' \emph{IEEE Sens. J.}, vol.~26, no.~8,
  pp. 12\,446--12\,459, Apr. 2026.

\bibitem{8731897}
W.~Lin, S.~Qian, and T.~Matsumoto, ``Lossy-forward relaying for lossy
  communications: Rate-distortion and outage probability analyses,'' \emph{IEEE
  Trans.\ Wirel.\ Commun.}, vol.~18, no.~8, pp. 3974--3986, Aug. 2019.

\bibitem{WegmanCarter1981}
M.~N. Wegman and J.~L. Carter, ``New hash functions and their use in
  authentication and set equality,'' \emph{J. Comput.\ Syst.\ Sci.}, vol.~22,
  no.~3, pp. 265--279, June 1981.

\bibitem{6671968}
C.~Tian, J.~Chen, S.~N. Diggavi, and S.~Shamai, ``Optimality and approximate
  optimality of source-channel separation in networks,'' \emph{IEEE Trans.\
  Inf.\ Theory}, vol.~60, no.~2, pp. 904--918, Feb. 2014.

\bibitem{7243329}
B.~Bandemer, A.~El~Gamal, and Y.-H. Kim, ``Optimal achievable rates for
  interference networks with random codes,'' \emph{IEEE Trans.\ Inf.\ Theory},
  vol.~61, no.~12, pp. 6536--6549, Dec 2015.

\end{thebibliography}
	
\end{document}